\documentclass[11pt]{article}
\usepackage[a4paper,margin=28mm]{geometry}
\usepackage{amsmath,amssymb,amsthm,mathtools,bm}
\usepackage{enumitem}
\usepackage{authblk}
\usepackage{xurl}
\usepackage[hidelinks]{hyperref}

\numberwithin{equation}{section}

\newtheorem{definition}{Definition}[section]

\newtheorem{proposition}[definition]{Proposition}
\newtheorem{remark}[definition]{Remark}

\newcommand{\grad}{\operatorname{grad}}

\newcommand{\cK}{{\mathcal K}}

\title{A Note on Geometric Spot Response and Smile Transport}
\author{Tatsuki Nakajima}
\date{\today}

\begin{document}
\maketitle

\begin{abstract}
We study the spot response of the implied-volatility smile in the short-maturity regime and relate it to the geometry of the underlying diffusion.
A spot response defined through quadratic covariation admits a geometric interpretation, for Markov diffusions, as a directional derivative along the metric normal to log-forward level sets.
Applying this response to short-maturity implied volatility defines a model-induced smile transport field.
For a translation-invariant one-factor stochastic-volatility (1FSV) model, the Hamilton--Jacobi relation constrains the leading finite-moneyness transport in terms of the least action and its strike derivative.
Its at-the-money expansion recovers the known universal short-maturity skew-stickiness ratio and shows that the first non-universal transport coefficient can be expressed using Gaussian curvature of the diffusion metric.
The resulting framework provides a geometric reformulation of the known static--dynamic restriction in 1FSV models, linking quadratic-covariation response to short-time diffusion geometry.
\end{abstract}

\section{Introduction}
An implied-volatility smile is a static observable that encodes the strike dependence of option prices at a given point in time.
From the perspective of model risk and hedging, however, reproducing the current smile is not sufficient; one must also understand how the smile responds to movements in the underlying.

A standard quantity used to characterize this response is the Skew Stickiness Ratio (SSR).
Bergomi introduced the SSR by normalizing the response of at-the-money implied volatility to a spot move by the ATM skew \cite{bergomi2009}.
More generally, the relation between implied-volatility dynamics and spot-volatility dynamics has also been studied by Durrleman\cite{durrleman2010}.
Recent results on the short-maturity behavior of the SSR include Friz--Gatheral \cite{frizgatheral2025} and Fukasawa\cite{fukasawalocalvol2026}.
In particular, Fukasawa \cite{fukasawa2026} formulated the SSR for continuous semimartingales in terms of quadratic covariation.

Higher-order corrections to the SSR have also been studied.
Using the Bergomi--Guyon expansion \cite{bergomiguyon2012}, Bourgey--Delemotte--De Marco \cite{bourgey2026} derived refined vol-of-vol expansions for the SSR.
More recently, Che--Das \cite{chedas2026} interpreted the SSR as the zeroth-order coefficient of a spot-driven transport of the entire implied-variance surface and introduced a hierarchy of transport jets beyond the ATM response.
Their revised formulation also discusses the limitation of a bounded pure-transport representation at smile extrema and introduces a residual source term for responses that cannot be represented by transport alone.

Separately, the short-maturity asymptotics of stochastic volatility diffusions admit a differential geometric description.
The relation between the leading exponential behavior of the heat kernel and Riemannian distance goes back to Varadhan \cite{varadhan1967} and Molchanov \cite{molchanov1975}.
For geometric background on Riemannian geometry and Laplace operators, we refer to Eguchi--Gilkey--Hanson \cite{eguchi1980}.
Applications of this geometric structure to stochastic volatility asymptotics include Henry-Labord\`ere \cite{henrylabordere2005}.
In particular, Berestycki--Busca--Florent \cite{berestycki2004} showed that, for general finite-dimensional stochastic volatility diffusions, the leading short maturity implied volatility is characterized by an eikonal/Hamilton--Jacobi equation.
Short-time asymptotics for the Heston model were studied by Forde--Jacquier \cite{fordejacquier2009}, while short-time results for ATM skew and curvature were obtained, among others, by Al\`os--Le\'on \cite{alosleon2017} and El Euch--Fukasawa--Gatheral--Rosenbaum \cite{eleuch2019}.

These two lines of work concern different geometric structures.
One describes the transport of the implied volatility surface, while the other concerns the Riemannian geometry of the state space of the
underlying diffusion.
The aim of this paper is to connect these two structures directly in the short-maturity regime.

We begin by extending the quadratic-covariation ratio appearing in Fukasawa's formulation of SSR to a general observable $f$, thereby
defining the spot-response derivative $D_x$.
For a Markov diffusion, this operator can be expressed in terms of the carr\'e du champ associated with the generator and therefore depends only on the second-order diffusion structure, not on the drift.
Geometrically, $D_x$ can be interpreted as a directional derivative along the metric-normal direction to the level sets of the log-forward.

Applying this operator to the implied volatility surface, we define a diffusion-induced transport field $v$ by
\begin{equation}
  D_x\sigma=v\,\partial_k\sigma.
\end{equation}
This construction is related to the transport field introduced by Che--Das, but the response directions are generally different.
They describe surface deformation under a coordinate spot move, whereas here the transport is taken along the spot-response direction $D_x$.

Expanding the transport field around ATM as
\begin{equation}
  v(k)=\beta+\eta k+\frac12\psi k^2+\cdots,
\end{equation}
the zeroth-order coefficient $\beta$ coincides with the SSR, while $\eta$ is the first transport jet beyond the SSR.

Explicit calculation of these quantities is performed for a translation-invariant Markov diffusion 1FSV model.
The main results are as follows.
The zeroth-order transport coefficient is $\beta=2$, recovering the known universality for this model class.
On the other hand, the first non-universal transport jet contains an explicit contribution proportional to the Gaussian curvature of the diffusion metric.
% \begin{equation}
%   \eta(V) = \eta_{\rm flat} - \alpha\left(\rho, V\right) \cK(V),
% \end{equation}
% where $\cK$ denotes the Gaussian curvature of the diffusion metric.
Thus, while the leading SSR is universal within this class, the next transport jet depends explicitly on the local Riemannian geometry of the diffusion.

At the same time, the short-maturity smile in this model class also contains the Gaussian curvature in its second-order ATM expansion.
Consequently, for fixed $\rho$, matching the static ATM smile up to second order also matches the first transport jet at leading short-maturity order.
The fact that the static smile and smile dynamics are not independent in Markov diffusion 1FSV models is well known\cite{bergomi2009,durrleman2010}.
Here we apply the classical eikonal/Hamilton--Jacobi discussion of Berestycki--Busca--Florent \cite{berestycki2004} to the spot-response transport and show how this constraint appears at finite moneyness.

The organization of this paper is as follows.
Section \ref{sec:ssr-intrinsic-transport} introduces the spot-response derivative and the associated transport field.
Section \ref{sec:explicit} derives the finite-moneyness relation and its ATM expansion for the translation-invariant Markov diffusion 1FSV class.
The geometric and Hamilton--Jacobi calculations are collected in the Appendix.

Our analysis is limited to local short-maturity asymptotics.
Finite-maturity effects are therefore outside the scope of this paper.
We also do not consider models without translation invariance in the log-forward direction, such as local-stochastic volatility models.
These extensions are discussed as directions for future work in Section \ref{sec:discussion}.

\section{Geometric interpretation of smile transport}
\label{sec:ssr-intrinsic-transport}

In this section, we extract the quadratic-covariation term that appears in the SSR and extend it to a general observable.
This defines the spot-response derivative $D_x$.
Applying $D_x$ to the implied-volatility surface gives a transport field closely related to that of Che--Das \cite{chedas2026}, but the two constructions are not identical.
Che--Das describe the spot-driven deformation of the implied-variance surface using a transport velocity field.
Here, instead, the response direction $D_x$ is determined by the quadratic covariation implied by the stochastic-volatility model, and we study the transport of the implied-volatility surface along this direction.
The resulting jet algebra has the same form, although the underlying response directions generally differ.
They coincide only under additional conditions identifying the coordinate spot direction with the quadratic-covariation spot-response direction.

\subsection{Spot-response derivative}
Fix a valuation time $t$ and maturity $T>t$, and write $\tau:=T-t$ for the time to maturity.
Let $F_t$ denote the forward price and define
\begin{equation}
 x_t:=\log F_t,
 \qquad
 k:=\log\frac{K}{F_t}.
\end{equation}
We write the implied volatility as $\sigma_t(k,\tau)$ and define the ATM implied volatility and ATM skew by
\begin{equation}
 I_t(\tau):=\sigma_t(0,\tau),
 \qquad
 s_t(\tau):= \left.\partial_k\sigma_t(k,\tau)\right|_{k=0}.
\end{equation}

Bergomi introduced the SSR by normalizing the local regression coefficient of ATM implied volatility on the log-forward move by the ATM skew \cite{bergomi2009}.
Formally, if
\begin{equation}
 d I_t(\tau) \simeq B_t(\tau)\,d x_t + \left(\text{orthogonal component}\right)
\end{equation}
then the SSR is
\begin{equation}
 R_t(\tau)=\frac{B_t(\tau)}{s_t(\tau)}.
\end{equation}

Fukasawa later gave a quadratic-covariation formulation of the SSR in the continuous semimartingale setting \cite{fukasawa2026}:
\begin{equation}
 R_t(\tau)=\frac{1}{s_t(\tau)}\frac{d\langle I(\tau),x\rangle_t}{d\langle x\rangle_t} \label{eq:fukasawa-ssr-ja}
\end{equation}
The quadratic-covariation ratio in \eqref{eq:fukasawa-ssr-ja} can be interpreted as a local projection coefficient.
To see this, suppose locally that
\begin{align}
 d x_t &= b_x\,d t + \bm{\xi}_t\cdot d\bm W_t,\\
 d I_t &= b_I\,d t + \bm{\eta}_t\cdot d\bm W_t
\end{align}
where $\bm W$ is an $m$-dimensional standard Brownian motion.
Then
\begin{equation}
 d\langle x\rangle_t =\|\bm\xi_t\|^2d t, \qquad d\langle I,x\rangle_t = (\bm\eta_t\cdot\bm\xi_t)dt,
\end{equation}
and hence
\begin{equation}
 \frac{d\langle I,x\rangle_t}{d\langle x\rangle_t} = \frac{\bm\eta_t\cdot\bm\xi_t}{\|\bm\xi_t\|^2}. \label{eq:projection-coeff-ja}
\end{equation}
This is the coefficient of the orthogonal projection of $\bm{\eta}_t$ onto the direction $\bm{\xi}_t$, since
\begin{equation}
 \bm\eta_t = \frac{\bm\eta_t\cdot\bm\xi_t}{\|\bm\xi_t\|^2}\bm\xi_t +\bm\eta_t^{\perp}, \qquad \bm\eta_t^{\perp}\cdot\bm\xi_t=0
\end{equation}
Thus, the SSR above extracts the projection coefficient of the ATM implied-volatility diffusion coefficient onto the span of the log-forward diffusion coefficient.

Motivated by this observation, we extend the same construction to an arbitrary semimartingale observable $f$.
\begin{definition}[Spot-response derivative]
  For $d\langle x\rangle_t>0$, define
  \begin{equation}
    D_xf := \frac{d\langle f,x\rangle_t} {d\langle x\rangle_t}. \label{eq:Dx-def-ja}
  \end{equation}
  The right-hand side is understood as a Radon--Nikodym derivative; that is, $D_xf$ is the predictable process satisfying: $d\langle f,x\rangle_t =(D_xf)_t\, d\langle x\rangle_t$.
\end{definition}
\begin{remark}[Skew-stickiness ratio]
  In particular, taking $f=I(\tau)$ gives SSR:
  \begin{equation}
   R_t(\tau) = \frac{D_x I_t(\tau)}{s_t(\tau)} \label{eq:ssr-Dx-ja}
  \end{equation}
\end{remark}

Throughout the paper, we restrict attention to a Markov diffusion
\begin{equation}
 d X_t^i = b^i(X_t)\,d t + \sigma^i{}_a(X_t)\,d W_t^a. \label{eq:markov-diffusion-ja}
\end{equation}
and denote its covariance tensor by
\begin{equation}
  a^{ij}(X):=\frac{d\langle X^i,X^j\rangle_t}{d t} = \sum_a\sigma^i{}_a\sigma^j{}_a. \label{eq:cometric-ja}
\end{equation}

For any smooth scalar functions $f$ and $h$, It\^o's lemma yields
\begin{equation}
 \frac{d\langle f(X),h(X)\rangle_t}{d t} = a^{ij}\partial_i f\,\partial_jh.\label{eq:covariation-cometric-ja}
\end{equation}
Accordingly, introducing $a(d f,d h) := a^{ij}\partial_if\,\partial_jh$, the spot-response derivative reads\footnote{
  The bilinear form appearing in \eqref{eq:covariation-cometric-ja} is determined by the same second-order structure as the carr\'e du champ associated with the Markov generator.
  Indeed, for $\mathcal L= b^i\partial_i + \frac12 a^{ij}\partial_{ij}$, and using the Bakry--\'Emery convention $\Gamma(f,h):=\frac{1}{2}\left[\mathcal L(fh)-f\mathcal Lh-h\mathcal Lf\right]$, we have
  \begin{equation}
    \Gamma(f,h)=\frac{1}{2}a^{ij}\partial_i f\,\partial_jh=\frac{1}{2} a(df,dh) \nonumber
  \end{equation}
  \cite{bakry2014}.
  Hence,
  \begin{equation}
    D_xf=\frac{\Gamma(f,x)}{\Gamma(x,x)}. \nonumber \label{eq:Dx-carré}
  \end{equation}
}
\begin{equation}
 D_xf = \frac{a(d f,d x)}{a(d x,d x)}. \label{eq:Dx-cometric-ja}
\end{equation}

\begin{remark}[Coordinate invariance of the spot-response derivative]
The covariance tensor $a$ is a contravariant $2$-tensor, while $df$ and $dx$ are covectors.
Therefore $a(df,dx)$ and $a(dx,dx)$ are scalars independent of the choice of state coordinates.
It follows that $D_x$ is invariant under smooth changes of state coordinates i.e. $D_x$ does not depend on the choice of the coordinate.
Rather, it is determined geometrically by the diffusion tensor.
In particular, for a Markov diffusion, Fukasawa's regression coefficient depends only on the second-order diffusion tensor $a$; the drift does not contribute.
\end{remark}

% \begin{remark}[Riemannian representation of the spot-response direction]
When the covariance tensor $a=(a^{ij})$ is non-degenerate, it may be viewed as a co-metric, and its inverse
\begin{equation}
  g:=a^{-1}
\end{equation}
defines the corresponding Riemannian metric\cite{henrylabordere2005}.

For the scalar observable $x$, the Riemannian gradient is $(\grad_g x)^i = g^{ij}\partial_j x$.
Since $g^{ij}=a^{ij}$, its norm is
\begin{equation}
  \|\grad_g x\|_g^2 = g^{ij}\partial_i x\,\partial_j x = a(dx,dx)
\end{equation}
The Riemannian gradient $\grad_gx$ is normal, with respect to $g$, to the level sets $x=\mathrm{const.}$.
Hence the vector field
\begin{equation}
  X_{\mathrm{spot}} := \frac{\grad_g x}{\|\grad_g x\|_g^2} \label{eq:Xspot-normal}
\end{equation}
is the metric-normal direction normalized so that $X_{\mathrm{spot}}[x]=1$.
For any smooth function $f$,
\begin{equation}
  X_{\mathrm{spot}}[f] = \frac{a(df,dx)}{a(dx,dx)}= D_x f.
\end{equation}
Therefore, $D_x$ is generally different from the coordinate derivative $\partial_x$ and can instead be interpreted as differentiation along the metric normal to the level sets of the log-forward.
% \end{remark}

\subsection{Surface transport field}
Che--Das describe the spot-driven dynamics of the total implied variance
\begin{equation}
 w(k,x,\tau):=\tau\sigma^2(k,x,\tau)
\end{equation}
through the transport equation
\begin{equation}
 \partial_x w(k,x,\tau) = v_{\rm CD}(k,x,\tau;w)\,\partial_kw(k,x,\tau), \label{eq:che-das-ja}
\end{equation}
see \cite{chedas2026}.
Here, $v_{\rm CD}$ is a velocity field describing the transport of the variance surface in the $k$-direction as the forward changes.
Within this framework, the SSR is identified with the ATM value of the transport field, i.e. its zeroth-order coefficient.

Equation \eqref{eq:che-das-ja} extends the SSR from an ATM scalar quantity to a transport law for the full surface.
However, the derivative $\partial_x$ on the left-hand side is a coordinate derivative along the log-forward direction.
In a multifactor diffusion, a movement in the spot may be instantaneously associated with simultaneous movements in volatility factors.
Therefore, identifying the spot-response direction with the coordinate direction $\partial_x$ is not automatic.

Here we instead use the spot-response derivative $D_x$ as the response direction.
This allows us to relate the transport field directly to the Riemannian geometry associated with the underlying diffusion.

\begin{definition}[Diffusion-induced transport velocity]
For a model-generated implied-variance surface $w=w(X;k,\tau)$ depending on the state $X$, define the transport velocity $v_g$ by\footnote{
Strictly speaking, this gives a quotient representation $v_g=D_xw/\partial_k w$ on regions where $\partial_k w\neq0$.
At a smile extremum the response $D_xw$ remains well defined, whereas a bounded pure-transport representation need not exist; see Che--Das \cite{chedas2026} for the corresponding source-term extension.
}
\begin{equation}
 D_xw(X; k,\tau) = v_g(k,\tau)\partial_k w(X; k,\tau). \label{eq:vg-def-ja}
\end{equation}
When $D_x$ acts on $w$, the surface coordinates $(k,\tau)$ are held fixed, so that $D_x$ measures the state response at fixed moneyness.
\end{definition}

Since $w=\tau\sigma^2$ and $D_x$ is a first-order differential operator,
% $D_xw = 2\tau\sigma\,D_x\sigma$ and $\partial_kw = 2\tau\sigma\,\partial_k\sigma$.
%
we have
\begin{equation}
 D_x\sigma(k,\tau) = v_g(k,\tau)\partial_k\sigma(k,\tau). \label{eq:vg-sigma-ja}
\end{equation}

At the money, $k=0$, we have
\begin{equation}
 I(\tau)=\sigma(0,\tau),
 \qquad
 s(\tau)=\partial_k\sigma(0,\tau).
\end{equation}
Combining \eqref{eq:ssr-Dx-ja} and \eqref{eq:vg-sigma-ja} gives
\begin{equation}
 v_g(0,\tau) = \frac{D_xI(\tau)}{s(\tau)} = R(\tau). \label{eq:vg-ssr-ja}
\end{equation}
Thus, Fukasawa's SSR is precisely the ATM value of the diffusion-induced transport field defined by $D_x$.

The transport field $v_g(k,\tau)$ contains information beyond ATM.
Focusing on its local expansion around ATM, write
\begin{equation}
  v_g(X; k, \tau)=\beta(X, \tau)+\eta(X, \tau)k+\frac12\psi(X, \tau)k^2+\cdots. \label{eq:vjets}
\end{equation}
Likewise, expand the implied volatility around ATM as
\begin{equation}
  \sigma(X; k,\tau)=I(X, \tau)+s(X, \tau)k+\frac12c(X, \tau)k^2+\frac16q(X, \tau)k^3+\cdots.
\end{equation}
Using \eqref{eq:vg-sigma-ja}, we obtain
\begin{equation}
  D_x\left(I+sk+\frac12ck^2+\frac16qk^3+\cdots\right) =
  \left(\beta+\eta k+\frac12\psi k^2+\cdots\right)\left(s+ck+\frac12qk^2+\cdots\right).
\end{equation}
Matching powers of $k$ gives
\begin{align}
  D_xI&=\beta s, \label{eq:jet0}\\
  D_xs&=\beta c+\eta s, \label{eq:jet1}\\
  D_xc&=\beta q+2\eta c+\psi s. \label{eq:jet2}
\end{align}

The algebraic structure of these jet relations is the same as that of the transport-jet hierarchy introduced by Che--Das \cite{chedas2026}.
The distinction is that our response derivative $D_x$ is determined by quadratic covariation rather than by a coordinate spot move.

\section{Short Maturity Transport for 1F Markov Diffusion SV Class}

\label{sec:explicit}
In this section, we compute the leading short-maturity transport
\begin{equation}
  v_0(k,V):=\lim_{\tau\downarrow0}v_g(k,\tau)
\end{equation}
for a translation-invariant 1F Markov diffusion SV model.
Consider
\begin{align}
  &d x_t =-\frac12V_t\,dt+\sqrt{V_t}\,d W_t^1, \label{eq:forwardSDE}\\
  &d V_t = b(V_t)\,d t+\zeta(V_t)\,d W_t^2, \label{eq:varianceSDE}\\
  &d\langle W^1,W^2\rangle_t=\rho\,dt, \label{eq:corr}
\end{align}
where $V>0$, $\zeta(V)>0$, $0<|\rho|<1$.
The diffusion co-metric is
\begin{equation}
  a(x,V)=
  \begin{pmatrix}
    V & \rho\sqrt V\,\zeta(V)\\
    \rho\sqrt V\,\zeta(V) & \zeta(V)^2
  \end{pmatrix}.
  \label{eq:cometric}
\end{equation}
Therefore, the spot-response derivative \eqref{eq:Dx-cometric-ja} takes the form
\begin{equation}
  D_xf = \frac{a^{xx}\partial_xf+a^{Vx}\partial_Vf}{a^{xx}} = \left(\partial_x + \frac{\rho\zeta(V)}{\sqrt{V}}\partial_V\right)f. \label{eq:Dx-explicit}
\end{equation}
Since the off-diagonal component of $a$ is nonzero, the normal direction to the level sets of $x$ generally contains a $V$-directional component\footnote{
Formally, when $\rho=0$, the spot-response direction reduces to $X_{\rm spot}=\partial_x$.
}.

We now compute the transport field $v_0(k,V)$.
Because the model is translation invariant in the $x$-direction, the leading short-maturity implied volatility depends only on $V$ and the log-moneyness $k$, i.e. $\sigma_0=\sigma_0(k,V)$.
Hence, at fixed $k$,
\begin{equation}
  D_x\sigma_0  = \rho\frac{\zeta(V)}{\sqrt V}\partial_V\sigma_0.
  \label{eq:Dx-sigma-translation}
\end{equation}
Thus, in this translation-invariant class, the leading smile has no direct response in the $x$-direction; its nontrivial spot response arises entirely through the $V$-direction component.

\subsection{Finite-moneyness transport and Hamilton--Jacobi Reduction}
Let the current state be $q_0=(x_0,V_0)$.
For a strike $K$, define $x_K:=\log K$ and the terminal strike manifold
\begin{equation}
  \Sigma_K:=\{(x,V):x=x_K,\;V>0\}.
\end{equation}
Short-maturity heat-kernel asymptotics imply that the leading implied volatility $\sigma_0(k,V)$ can be expressed in terms of the least
action of the geodesic from $q_0$ to $\Sigma_K$,
\begin{equation}
  \Phi(k,V)  :=\inf_{\gamma:q_0\to\Sigma_K}\frac12\int_0^1g(\dot\gamma,\dot\gamma)ds, \label{eq:least-action}
\end{equation}
through
\begin{equation}
  \sigma_0(k,V)=\frac{|k|}{\sqrt{2\Phi(k,V)}}, \label{eq:sigma-Phi-main}
\end{equation}
see \cite{berestycki2004,henrylabordere2005}.

Combining \eqref{eq:vg-sigma-ja} and \eqref{eq:Dx-sigma-translation}, we obtain, for $k\neq0$\footnote{
  At $k=0$, the initial point lies on $\Sigma_K$, so both the geodesic distance and the least action vanish.
  The representation \eqref{eq:full-v-1} is therefore indeterminate at ATM, and its ATM value is understood through the limit $k\to0$.
  Away from ATM, the same representation is understood on regions where $\partial_k\sigma_0\neq0$, equivalently $2\Phi-k\Phi_k\neq0$.
},
\begin{equation}
  v_0(k,V) = -\frac{k\rho\zeta(V)\Phi_V(k,V)}{\sqrt V\,[2\Phi(k,V)-k\Phi_k(k,V)]}.\label{eq:full-v-1}
\end{equation}

At first sight, the transport field depends on $\Phi_V(k,V)$.
However, the least action satisfies the eikonal/Hamilton--Jacobi relation \cite{berestycki2004},
\begin{equation}
  V\Phi_k^2-2\rho\sqrt V\,\zeta(V)\Phi_k\Phi_V +\zeta(V)^2\Phi_V^2 =2\Phi. \label{eq:HJPhi}
\end{equation}
This provides a constraint that allows $\Phi_V$ to be eliminated.
A derivation of \eqref{eq:HJPhi} is given\footnote{
  Appendix \ref{app:HJ} uses the coordinate $r=x-x_K$, whereas here $k=x_K-x=-r$.
} in Appendix \ref{app:HJ}.

Solving \eqref{eq:HJPhi} for $\Phi_V$ gives
\begin{equation}
  \frac{\zeta(V)}{\sqrt V}\Phi_V =\rho\Phi_k \pm\sqrt{\frac{2\Phi}{V}-(1-\rho^2)\Phi_k^2}. \label{eq:PhiV-HJ}
\end{equation}
The sign is not arbitrary: the relevant branch is selected by continuity with the smooth minimizing solution.
We retain the symbol $\pm$ only to display the two algebraic branches.
Substituting \eqref{eq:PhiV-HJ} into \eqref{eq:full-v-1} yields
\begin{equation}
  v_0(k,V) = -\frac{k\rho\left[\rho\Phi_k \pm \sqrt{\dfrac{2\Phi}{V}-(1-\rho^2)\Phi_k^2}\right]} {2\Phi-k\Phi_k}.\label{eq:full-v-HJ}
\end{equation}

Thus, for a given current variance state $V$ and correlation parameter $\rho$, the leading short-maturity transport $v_0$ is constrained by the least action $\Phi(k,V)$ and its log-moneyness derivative $\Phi_k(k,V)$.

It is well known that, in 1F Markov diffusion SV models, the static volatility surface and its dynamics are not independent \cite{bergomi2009,durrleman2010}.
Equation \eqref{eq:full-v-HJ} makes explicit how this constraint appears in the leading short-maturity transport field $v_0$ through the
Hamilton--Jacobi structure.
In particular, the Hamilton--Jacobi equation constrains $\Phi_V$ in terms of $\Phi$ and $\Phi_k$.

\subsection{ATM expansion and the curvature--transport relation}
Around ATM, the leading short-maturity implied volatility admits the expansion
\begin{equation}
  \sigma_0(k,V)=\sqrt{V} +\frac{\rho\lambda(V)}{4}k+ \frac{\lambda(V)^2(2-\rho^2)+8\rho^2\cK(V)}{48\sqrt V} k^2 +O(k^3), \label{eq:vol_md}
\end{equation}
where
\begin{align}
  \lambda\left(V\right) &= \frac{\zeta\left(V\right)}{V},\\
  \cK \left(V\right) &=-\frac14\lambda^2+\frac{1}{2}V \lambda \frac{d\lambda}{dV}.
\end{align}
Here, $\lambda(V)$ can be interpreted as the diffusion coefficient of $\log V$, and $\cK(V)$ is the Gaussian curvature of the diffusion metric of the model \eqref{eq:forwardSDE}--\eqref{eq:corr}.
The derivation is given in Appendices \ref{app:geometry} and \ref{app:HJ}.

We now use this expansion to compute the coefficients in the $k$-expansion of the transport field.
Assuming $s\neq0$, the first two jet relations give
\begin{align}
  \beta &= \frac{D_xI}{s}, \label{eq:beta}\\
  \eta &= \frac{D_xs - \beta c}{s}. \label{eq:eta}%\\
  % \psi &= \frac{D_xc - \beta q -2\eta c}{s} \label{eq:psi}.
\end{align}

First, \eqref{eq:vol_md} gives $I=\sqrt V$ and $s=\rho\lambda/4$ at ATM.
Using \eqref{eq:Dx-sigma-translation}, we obtain
\begin{equation}
  D_xI =\rho\frac{\zeta \left(V\right)}{\sqrt V}\frac{d}{d V}\sqrt{V} = \frac{\rho \lambda}{2}.
\end{equation}
Thus, the zeroth-order jet relation $D_xI=\beta s$ yields
\begin{equation}
  \beta =2. \label{eq:beta-is-2}
\end{equation}
This recovers the well-known universal short-maturity limit of the SSR for 1F Markov diffusion SV models.

Next, 
\begin{equation}
  D_xs =\rho\frac{\zeta \left(V\right)}{\sqrt V}\frac{d}{d V}\left(\frac{\rho\lambda(V)}{4}\right) = \frac{\rho^2\zeta(V)(V\zeta'(V)-\zeta(V))}{4V^{5/2}}. \label{eq:Dxs}
\end{equation}
Substituting into \eqref{eq:eta} yields
\begin{equation}
  \eta(V) =\frac{\lambda(V)}{3\rho\sqrt V}\left(\frac52\rho^2-2\right)-\frac{2\rho}{3\lambda(V)\sqrt V}\,\cK(V). \label{eq:etaK}
\end{equation}

Thus, while the leading transport coefficient $\beta$ is universal within this model class, the first non-universal transport jet $\eta$
depends explicitly on the Gaussian curvature of the diffusion metric.

\section{Discussion}
\label{sec:discussion}

We introduced the spot-response derivative $D_x$ by extending the quadratic-covariation response underlying the SSR to a general observable.
For Markov diffusions, $D_x$ is determined entirely by the diffusion tensor.
Applying this operator to the implied-volatility surface provides a direct link between spot-driven surface transport and the geometry of the underlying diffusion.

For the 1F Markov diffusion SV class considered in this paper, the ATM expansion of the short-maturity transport field yields \eqref{eq:beta-is-2} and \eqref{eq:etaK}.
The first relation, $\beta=2$, recovers the universality of the short-maturity SSR in this model class.
In particular, $\beta$ does not distinguish between different local Riemannian geometries.
By contrast, the first non-universal transport jet $\eta$ depends explicitly on the Gaussian curvature $\cK$.
Thus, curvature information first appears beyond the universal leading coefficient.

This is consistent with the known relation between the static smile and the curvature of the diffusion metric.
Indeed, the quadratic coefficient of the ATM smile, $c$, satisfies
\begin{equation}
  c=\frac{\lambda^2(2-\rho^2)+8\rho^2\cK}{24\sqrt V}
\end{equation}
This relation provides a geometric reinterpretation of the short-maturity smile asymptotics.
Combining it with the spot-response relations shows how the same local diffusion geometry constrains both the static smile and its transport.

More explicitly, eliminating $\lambda$ and $\cK$ gives
\begin{equation}
  \eta=-\frac{c}{2s}+\frac{3s}{I}-\frac{2s}{I\rho^2}. \label{eq:eta-static-jet}
\end{equation}
% Here we used $I=\sqrt V$ and $s=\rho\lambda/4$.
% 
Therefore, at fixed $\rho$ and to leading short-maturity order, $\eta$ is not an independent dynamic degree of freedom once the static ATM
2-jet $(I,s,c)$ is specified.
Equation \eqref{eq:eta-static-jet} can instead be interpreted as a model-imposed consistency relation between the static smile and spot-response transport.

It is well known that, in 1F Markov diffusion SV models, the static smile and its dynamics are subject to structural constraints.
The finite-moneyness transport relation \eqref{eq:full-v-HJ} provides another realization of this restriction.
In our formulation, the restriction is encoded through the Hamilton--Jacobi equation satisfied by the least action.
In the 1F setting, the Hamilton--Jacobi equation allows the derivative $\Phi_V$ to be expressed in terms of $\Phi$ and $\Phi_k$.
This indicates that the restriction is intrinsic to this model class.
The reduction above relies essentially on the one-factor structure.
Its extension to general multifactor stochastic-volatility models is
left for future work.
%The situation changes in a multi-factor stochastic-volatility model.
%With volatility factors $V_1,\ldots,V_N$, the Hamilton--Jacobi equation involves multiple derivatives $\Phi_{V_1},\ldots,\Phi_{V_N}$ whereas it provides only a single scalar constraint among them.
%Consequently, in general, these derivatives cannot be determined uniquely from $\Phi$ and $\Phi_k$ alone.
%In this sense, the reduction obtained in \eqref{eq:full-v-HJ} is not generally available in the multi-factor setting.

This observation also suggests a possible application to model risk management.
One may compare the spot-response coefficients inferred from realized market dynamics with those implied by the static smile through the consistency relations derived above.
The discrepancy between the two provides a natural diagnostic of model misspecification.
Relating such discrepancies to hedge P\&L or to quantitative measures of model risk is left for future work.

The present analysis has several limitations.
First, beyond the leading short-maturity approximation, additional information enters through the drift, heat-kernel prefactors, and higher-order asymptotic terms.
Second, in models with explicit spot dependence, such as local stochastic volatility models, the spot-response derivative contains both an explicit $x$-derivative and a contribution from the correlated volatility factor.
Understanding how these two effects modify the static--dynamic consistency relations derived here is a natural direction for future work.

\appendix

\section{Geometry of a Translation Invariant Markov SV class}
\label{app:geometry}

For the model \eqref{eq:forwardSDE}--\eqref{eq:corr}, the diffusion tensor is, as given in \eqref{eq:cometric},
\begin{equation}
  a(x,V)=
  \begin{pmatrix}
    V & \rho\sqrt V\,\zeta(V)\\
    \rho\sqrt V\,\zeta(V) & \zeta(V)^2
  \end{pmatrix}.
\end{equation}
Its determinant is
\begin{equation}
  \det a=(1-\rho^2)V\zeta(V)^2>0,
\end{equation}
so the diffusion tensor is non-degenerate and admits an inverse.
The corresponding Riemannian metric $g=a^{-1}$ is
\begin{equation}
  g=\frac{1}{(1-\rho^2)V\zeta^2}
  \begin{pmatrix}
    \zeta^2 & -\rho\sqrt V\,\zeta\\
    -\rho\sqrt V\,\zeta & V
  \end{pmatrix}.
\end{equation}
Hence the line element is
\begin{equation}
  d s^2=\frac{1}{1-\rho^2}\left[\frac{d x^2}{V} -\frac{2\rho\,d x\,d V}{\sqrt V\,\zeta(V)} +\frac{d V^2}{\zeta(V)^2}\right].
  \label{eq:metricline}
\end{equation}

Introduce a new coordinate $y$ by
\begin{equation}
  dy=\frac{\sqrt V}{\zeta(V)}dV, \label{eq:ycoord}
\end{equation}
and define
\begin{equation}
  X=\frac{x-\rho y}{\sqrt{1-\rho^2}}. \label{eq:Xcoord}
\end{equation}
Then \eqref{eq:metricline} becomes
\begin{equation}
  d s^2=\frac{d X^2+d y^2}{V(y)}. \label{eq:conformalmetric}
\end{equation}
Thus, this two-dimensional diffusion geometry is conformally flat, with
\begin{equation}
  e^{2\phi(y)}=\frac1{V(y)}, \qquad \phi(y)=-\frac12\log V(y).
\end{equation}

For a two-dimensional conformal metric, $d s^2=e^{2\phi}(d X^2+d y^2)$, Gaussian curvature is
\begin{equation}
  \cK=-e^{-2\phi}\left(\partial_X^2\phi+\partial_y^2\phi\right).
\end{equation}
In the present setting, $\phi=\phi(y)$, so
\begin{equation}
  \cK=-V\phi''(y).
\end{equation}
Moreover, \eqref{eq:ycoord} gives
\begin{equation}
  \frac{d V}{d y}=\frac{\zeta(V)}{\sqrt V}.
\end{equation}
A direct calculation then gives the following result.
\begin{proposition}[Gaussian curvature for general $\zeta(V)$]
The Gaussian curvature of the diffusion metric \eqref{eq:metricline} associated with the model \eqref{eq:forwardSDE}--\eqref{eq:corr} is
\begin{equation}
  \cK(V)= \frac{\zeta(V)\zeta'(V)}{2V} -\frac{3\zeta(V)^2}{4V^2}. \label{eq:curvature_general}
\end{equation}
\end{proposition}

\begin{proof}
Since $\phi=-\frac12\log V$,
\begin{equation}
  \phi_y=-\frac{\zeta}{2V^{3/2}},
\end{equation}
and therefore
\begin{equation}
  \phi_{yy}=-\frac{\zeta\zeta'}{2V^2}+\frac{3\zeta^2}{4V^3}.
\end{equation}
Using $\cK=-V\phi_{yy}$ yields \eqref{eq:curvature_general}.
\end{proof}

For later convenience, define
\begin{equation}\lambda(V):=\frac{\zeta(V)}{V}. \label{eq:lambda}
\end{equation}
The quantity $\lambda(V)$ may be interpreted as the local diffusion coefficient of $\log V$, or equivalently as the instantaneous relative volatility of the variance process.
Indeed,
\begin{equation}
  d\log V_t =\left(\frac{b(V_t)}{V_t}-\frac12\frac{\zeta(V_t)^2}{V_t^2}\right)dt +\lambda(V_t)\,d W_t^2.
\end{equation}
Substituting $\zeta=\lambda V$ into \eqref{eq:curvature_general} gives
\begin{equation}
  \cK=-\frac14\lambda^2+\frac12\lambda V\lambda'. \label{eq:curvature_lambda}
\end{equation}

\section{Derivation of the Asymptotic Form of the Implied Volatility}
\label{app:HJ}

In this section, we derive \eqref{eq:vol_md}.
Let the current state be $q_0=(x_0,V_0)$.
For a strike $K$, define $x_K:=\log K$ and introduce the terminal strike manifold
\begin{equation}
  \Sigma_K:=\{(x,V):x=x_K,\;V>0\}.
\end{equation}

As discussed in \cite{varadhan1967,molchanov1975,henrylabordere2005,armstrong2017}, the leading short-time heat-kernel asymptotics are governed by the minimum geodesic distance from the current state to the terminal manifold.
The Lagrangian
\begin{equation}
  L(q,\dot{q}) = \frac{1}{2} g_{ij}\dot{q}^i\dot{q}^j \label{eq:lagrangian}
\end{equation}
defines the action functional
\begin{equation}
  \mathcal S_\tau[\gamma] := \int_0^\tau L(\gamma(t),\dot\gamma(t))\,dt.
\end{equation}
For this purely kinetic Lagrangian, this is the Riemannian energy functional.

For a time horizon $\tau$, define the minimum action
\begin{equation}
  S(q,\tau):= \inf_{\substack{\gamma(0)=q\\ \gamma(\tau)\in\Sigma_K}}\mathcal S_\tau[\gamma].
\end{equation}

On the unit time interval, define
\begin{equation}
  \Phi(q;K) := S(q,1) = \inf_{\substack{\gamma(0)=q\\ \gamma(1)\in\Sigma_K}} \frac12 \int_0^1 g_{\gamma(s)} \bigl(\dot\gamma(s),\dot\gamma(s)\bigr)\,ds. \label{eq:Phi-def}
\end{equation}
Thus,
\begin{equation}
  \Phi(q;K) = \frac12 d_g(q,\Sigma_K)^2.
\end{equation}
Throughout this paper, we refer to $\Phi$ as the least action, with the convention that the time interval has been normalized to
unit length.

For the Lagrangian \eqref{eq:lagrangian}, the canonical momentum is $p_i=g_{ij}\dot q^j$.
Switching to the Hamiltonian form by a Legendre transform gives
\begin{equation}
  H(q,p)=\frac12a^{ij}(q)p_ip_j.
\end{equation}
For the model \eqref{eq:forwardSDE}--\eqref{eq:corr}, this becomes
\begin{equation}
  H=\frac12\left[Vp_x^2+2\rho\sqrt V\,\zeta\,p_xp_V+\zeta^2p_V^2\right]. \label{eq:Hamiltonian}
\end{equation}
%
% To make the time scaling explicit, define
% \begin{equation}
%   \Phi(q;K) := \inf_{\substack{\gamma(0)=q\\ \gamma(1)\in\Sigma_K}}\frac12\int_0^1 g_{\gamma(s)}\bigl(\dot\gamma(s),\dot\gamma(s)\bigr)ds.
%   \label{eq:Phi-def}
% \end{equation}
% Thus, $\Phi(q;K)$ is the minimum value of the Riemannian energy functional over paths joining $q$ to the strike manifold.
% Equivalently,
% \begin{equation}
%   \Phi(q;K) = \frac12 d_g(q,\Sigma_K)^2 .
% \end{equation}
% 
For a time horizon $\tau$, reparametrizing the same path by $t=\tau s$ gives
\begin{equation}
  S(q,\tau) = \frac{\Phi(q;K)}{\tau}.
  \label{eq:S-Phi}
\end{equation}

The value function $S(q,\tau)$ satisfies the Hamilton--Jacobi equation
\begin{equation}
  \partial_\tau S + H(q,\nabla S) =0. \label{eq:HJ-time}
\end{equation}
Since the Hamiltonian is quadratic in momentum, substituting \eqref{eq:S-Phi} into \eqref{eq:HJ-time} gives
\begin{equation}
  H(q,\nabla\Phi)=\Phi \label{eq:stationaryHJ}
\end{equation}
The boundary condition is
\begin{equation}
  \Phi(q;K)=0,  \qquad q\in\Sigma_K. \label{eq:boundaryPhi}
\end{equation}

We now introduce the coordinate
\begin{equation}
  r:=x-x_K
\end{equation}
measured from the strike manifold.
Since the model is translation invariant in the $x$-direction, we write $\Phi=\Phi(r,V)$.
Because $\Phi=0$ at $r=0$ and the minimum action starts at quadratic order in the displacement from the terminal manifold, we write
\begin{equation}
  \Phi(r,V) =A_2(V)r^2+A_3(V)r^3+A_4(V)r^4+O(r^5).
  \label{eq:PhiExpansion}
\end{equation}

Writing \eqref{eq:stationaryHJ} explicitly gives
\begin{equation}
  \Phi =\frac12V\Phi_r^2+ \rho\sqrt V\,\zeta\,\Phi_r\Phi_V+ \frac12\zeta^2\Phi_V^2.
  \label{eq:HJexplicit}
\end{equation}
Matching powers of $r$ gives the following coefficients.

\begin{proposition}[Hamilton--Jacobi coefficients]
\begin{align}
  A_2(V)&=\frac1{2V}, \label{eq:A2}\\
  A_3(V)&=\frac{\rho\zeta(V)}{4V^{5/2}}, \label{eq:A3}\\
  A_4(V)&=\frac{(23\rho^2-4)\zeta(V)^2-8\rho^2V\zeta(V)\zeta'(V)}{96V^4}.\label{eq:A4}
\end{align}
\end{proposition}

\begin{proof}
At order $r^2$,
\begin{equation}
  A_2=2VA_2^2
\end{equation}
which gives \eqref{eq:A2}.
At order $r^3$,
\begin{equation}
  A_3=6VA_2A_3+2\rho\sqrt V\,\zeta A_2A_2'
\end{equation}
and substituting $A_2=1/(2V)$ yields \eqref{eq:A3}.

At order $r^4$,
\begin{equation}
  A_4={}\frac V2\left(9A_3^2+16A_2A_4\right) +\rho\sqrt V\,\zeta\left(2A_2A_3'+3A_3A_2'\right)+\frac{\zeta^2}{2}(A_2')^2. \label{eq:A4intermediate}
\end{equation}
Substituting $A_2$, $A_3$, and their derivatives and simplifying gives \eqref{eq:A4}.
The intermediate algebra is collected in Appendix~\ref{app:A4}.
\end{proof}

Evaluating at the current state,
\begin{equation}
  k:=\log\frac{K}{F_0^T}=x_K-x_0,
  \qquad r_0=x_0-x_K=-k.
\end{equation}
Hence, \eqref{eq:PhiExpansion} gives
\begin{equation}
  \Phi(k,V) = \frac{k^2}{2V}-\frac{\rho\zeta}{4V^{5/2}}k^3 +\frac{(23\rho^2-4)\zeta^2-8\rho^2V\zeta\zeta'}{96V^4}k^4 +O(k^5). \label{eq:PhiK_appendix}
\end{equation}

The leading exponential factor in the short-maturity option price is therefore governed by
\begin{equation}
  \exp\left[-\frac{\Phi(k,V)}{\tau}\right]
\end{equation}
For the Black model with implied volatility $\sigma_0(k,V)$, the corresponding leading exponential term is
\begin{equation}
  \exp\left[-\frac{k^2}{2\sigma_0(k,V)^2\tau}\right]
\end{equation}
Matching the two exponents gives
\begin{equation}
  \Phi(k,V)=\frac{k^2}{2\sigma_0(k,V)^2}. \label{eq:PhiIV}
\end{equation}

We now expand the leading short-maturity smile around ATM as
\begin{equation}
  \sigma_0(k,V)=I(V)+s(V)k+\frac12c(V)k^2+O(k^3). \label{eq:IVjets}
\end{equation}
It follows that
\begin{equation}
  \frac{k^2}{2\sigma_0^2} =\frac{k^2}{2I^2} -\frac{s}{I^3}k^3 +\left(\frac{3s^2}{2I^4}-\frac{c}{2I^3}\right)k^4 +O(k^5).\label{eq:appendix_BlackActionExpansion}
\end{equation}

\begin{proposition}[ATM level, skew, smile curvature]
Matching the coefficients in \eqref{eq:PhiK_appendix} and \eqref{eq:appendix_BlackActionExpansion} gives
\begin{align}
  I(V)&=\sqrt V, \label{eq:I}\\
  s(V)&=\frac{\rho\zeta(V)}{4V}=\frac{\rho\lambda(V)}4 \label{eq:s}\\
  c(V)&=\frac{4\rho^2V\zeta\zeta'+(2-7\rho^2)\zeta^2}{24V^{5/2}}. \label{eq:c_zeta}
\end{align}
\end{proposition}

Using \eqref{eq:curvature_general}, this can be rewritten as
\begin{equation}
  c(V) =\frac{\lambda(V)^2(2-\rho^2)+8\rho^2\cK(V)}{24\sqrt V}.
\end{equation}
Substituting this together with $I=\sqrt V$ and $s=\rho\lambda/4$ into \eqref{eq:IVjets} yields \eqref{eq:vol_md}.

\section{Calculation of the \texorpdfstring{$A_4$}{A4} coefficient}
\label{app:A4}

From \eqref{eq:PhiExpansion},
\begin{align}
  \Phi_r&=2A_2r+3A_3r^2+4A_4r^3+O(r^4),\\
  \Phi_V&=A_2'r^2+A_3'r^3+A_4'r^4+O(r^5).
\end{align}
Hence, the coefficients of order $r^4$ are
\begin{align}
  (\Phi_r)^2&:\quad 9A_3^2+16A_2A_4,\\
  \Phi_r\Phi_V&:\quad 2A_2A_3'+3A_3A_2',\\
  (\Phi_V)^2&:\quad (A_2')^2.
\end{align}
Therefore,
\begin{align}
  A_4={}&\frac V2(9A_3^2+16A_2A_4)+\rho\sqrt V\,\zeta(2A_2A_3'+3A_3A_2')+\frac{\zeta^2}{2}(A_2')^2.
\end{align}
Using
\begin{equation}
  A_2=\frac1{2V},\qquad A_2'=-\frac1{2V^2},
\end{equation}
and
\begin{equation}
  A_3=\frac{\rho\zeta}{4V^{5/2}},
  \qquad
  A_3'=\frac\rho4\left(\zeta'V^{-5/2}-\frac52\zeta V^{-7/2}\right),
\end{equation}
we obtain
\begin{align}
  A_4={}&4A_4 +\frac{9\rho^2\zeta^2}{32V^4}+\frac{\rho^2\zeta\zeta'}{4V^3} -\frac{\rho^2\zeta^2}{V^4} +\frac{\zeta^2}{8V^4}.
\end{align}
Thus,
\begin{equation}
  -3A_4=\frac{\rho^2\zeta\zeta'}{4V^3}-\frac{23\rho^2\zeta^2}{32V^4} +\frac{\zeta^2}{8V^4},
\end{equation}
and hence
\begin{equation}
  A_4=\frac{(23\rho^2-4)\zeta^2-8\rho^2V\zeta\zeta'}{96V^4}.
\end{equation}

%\bibliographystyle{unsrturl}
%\bibliography{references}

\end{document}